\documentclass[11pt]{article}

\usepackage[preprint]{acl}

\usepackage{times}
\usepackage{latexsym}
\usepackage[T1]{fontenc}
\usepackage[utf8]{inputenc}
\usepackage{microtype}
\usepackage{inputenc}

\usepackage{graphicx}
\usepackage{amsmath}
\usepackage{amssymb}
\usepackage{booktabs}
\usepackage{multirow}
\usepackage{subcaption}
\usepackage{siunitx}
\usepackage{xcolor}
\usepackage{comment}
\usepackage{pifont}
\newcommand{\cmark}{\ding{51}}
\newcommand{\xmark}{\ding{55}}

\title{End-to-end Streaming Speaker-Attributed ASR for Continuous Audio}

\author{
{\bfseries
Abhinav Jain$^{*}$\qquad Soumyajit Mitra$^{*}$\qquad Prabhat Pandey$^{*}$
}\\[0.5ex]
{\bfseries
Mohamed Rizwan Khan$^{\dagger}$\qquad K V Vijay Girish$^{\dagger}$}
\\[1ex]
  Amazon AGI\\[1ex]
  Correspondence: \texttt{\{jabhinv, ssomit, panprabh\}@amazon.com}
}

\usepackage{enumitem}

\begin{document}

\maketitle
% Author notes: explicit symbols in \author, notes printed once here (omitted in the anonymized review copy).
\makeatletter
\ifacl@anonymize\else
  {\renewcommand{\thefootnote}{$*$}\footnotetext{Equal contribution, listed alphabetically by last name.}}
  {\renewcommand{\thefootnote}{$\dagger$}\footnotetext{Work done while at Amazon.}}
\fi
\makeatother

\begin{abstract}
Speaker-attributed automatic speech recognition (SA-ASR) on continuous audio must answer ``who spoke what and when'' as the audio arrives: transcribing overlapping speech, attributing every word to a speaker, and keeping those speaker labels consistent over recordings with no fixed end, all at low latency.
Most existing SA-ASR systems assume offline processing of short, pre-segmented audio, and streaming systems either do not scale to long recordings or sacrifice accuracy.
We present SPARC, an end-to-end streaming SA-ASR framework that consumes audio in fixed chunks whose length exposes a controllable accuracy–latency trade-off.
A sliding context window with online enrollment keeps speaker labels consistent over recordings of arbitrary length, using no external speaker model, clustering, or offline reconciliation.
We train it on a large-scale synthetic multi-speaker corpus with multi-task training, and refine it with direct preference optimization on its own continuous-inference outputs.
On full-length AMI recordings, SPARC at low latency more than halves the cpWER of the previous end-to-end streaming system (31.9\% on IHM-Mix, 44.7\% on SDM), and it sets a new short-form state of the art on utterance-group AMI: 12.3\% and 17.9\%.
\end{abstract}

\section{Introduction}

Understanding overlapping, multi-speaker speech is a core problem in speech and language processing,
underpinning meeting transcription, conversational analytics, automatic captioning and
human--computer interaction \cite{janin2003icsi, carletta2005ami, barker2018fifth, mitra26_interspeech}. Two tasks central in this context are speaker diarization \cite{tranter2006overview, anguera2012speaker} and speaker-attributed automatic speech recognition (SA-ASR) \cite{fiscus2007rich}. Speaker diarization answers \emph{``who spoke
when''} by estimating, for each speaker, the time regions in which that speaker is active, usually at the frame or segment level and less often at
the word or utterance level. SA-ASR answers \emph{``who spoke what''}: the system must transcribe the audio
\emph{and} assign every recognized word to its speaker. SA-ASR is therefore a joint problem, coupling
speech recognition with speaker counting and either diarization (relative attribution) or speaker
identification (absolute attribution). Relative attribution assigns anonymous labels that need only be consistent within a
recording~\cite{shafey2019joint, kanda2022transcribe}, whereas absolute attribution maps
each word to a named speaker from a supplied speaker inventory~\cite{kanda2020joint}.

The last decade has seen SA-ASR move from modular cascades that reconcile separately trained components
afterwards, typically ASR with speaker diarization \cite{park2022review, wang2024diarizationlm} or speech
separation with ASR \cite{chen2020continuous}, sometimes all three \cite{yoshioka2019advances,
raj2021integration}, to end-to-end (E2E) models that unify speaker counting,
overlapped-speech recognition and attribution in a single network \cite{yu2017recognizing, seki2018purely,
kanda2020joint, kanda2021end}. Yet existing systems handle only short-form audio, run only offline, or
process long-form recordings without streaming: decoding short segments independently leaves
speaker labels inconsistent across segments, and restoring consistency requires post-hoc clustering,
stitching or reconciliation \cite{chang2021hypothesis, kanda2022transcribe, cornell2024one}, all inherently
offline.
%Offline processing suffices for some applications, but others, such as live captioning and meeting assistance, operate on continuous audio and demand low-latency output.

We present \textbf{SPARC} (Streaming sPeaker-Attributed Recognition for Continuous audio), a streaming
speech large-language-model (LLM) framework for SA-ASR. Our main contributions are:
(1)~\emph{Chunk-wise
decoding} serializes speaker labels, words and utterance timestamps into one token stream, and a single model
trained across chunk sizes exposes a tunable accuracy--latency trade-off. (2)~\emph{Online enrollment} feeds
encoder embeddings of representative utterances, selected from the model's own outputs, back into a sliding
context window, keeping speaker labels consistent over arbitrarily long recordings without an external
speaker model. (3)~A \emph{training recipe} combining ${\sim}$115k hours of simulated multi-speaker audio,
multi-task supervision with partial enrollment, and direct preference optimization on the model's own
continuous-inference outputs. As a single end-to-end model at low latency, SPARC more than halves the cpWER
of the previous end-to-end streaming system on full-length AMI recordings, outperforms the strongest offline systems on Fisher and
achieves the best reported cpWER on utterance-group short-form AMI.

\begin{figure}[t]  % Use figure* for spanning both columns
    \centering
    \includegraphics[width=0.48\textwidth, keepaspectratio]{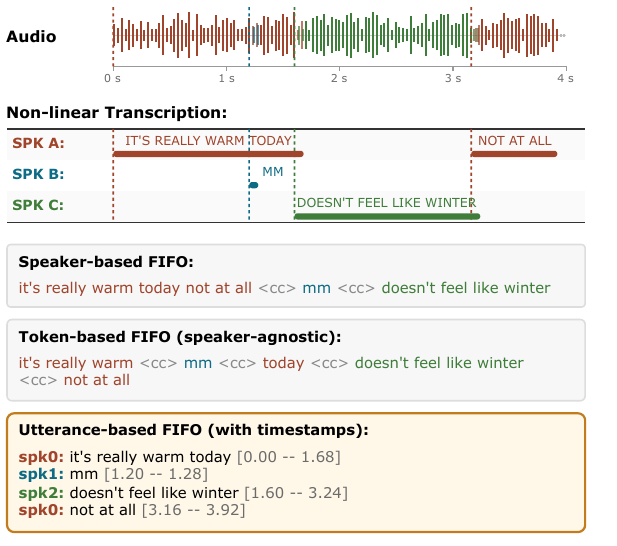}
    \caption{Serialization schemes for serialized output training in multi-speaker ASR. SPARC emits
rich \emph{utterance-based} FIFO output: a speaker label, its text,
and its time boundaries per utterance.}
    \label{fig:sot}
% \vspace{-1mm}
\end{figure}

\begin{figure*}[t]  % Use figure* for spanning both columns
    \centering
    \includegraphics[width=1.0\textwidth, keepaspectratio]{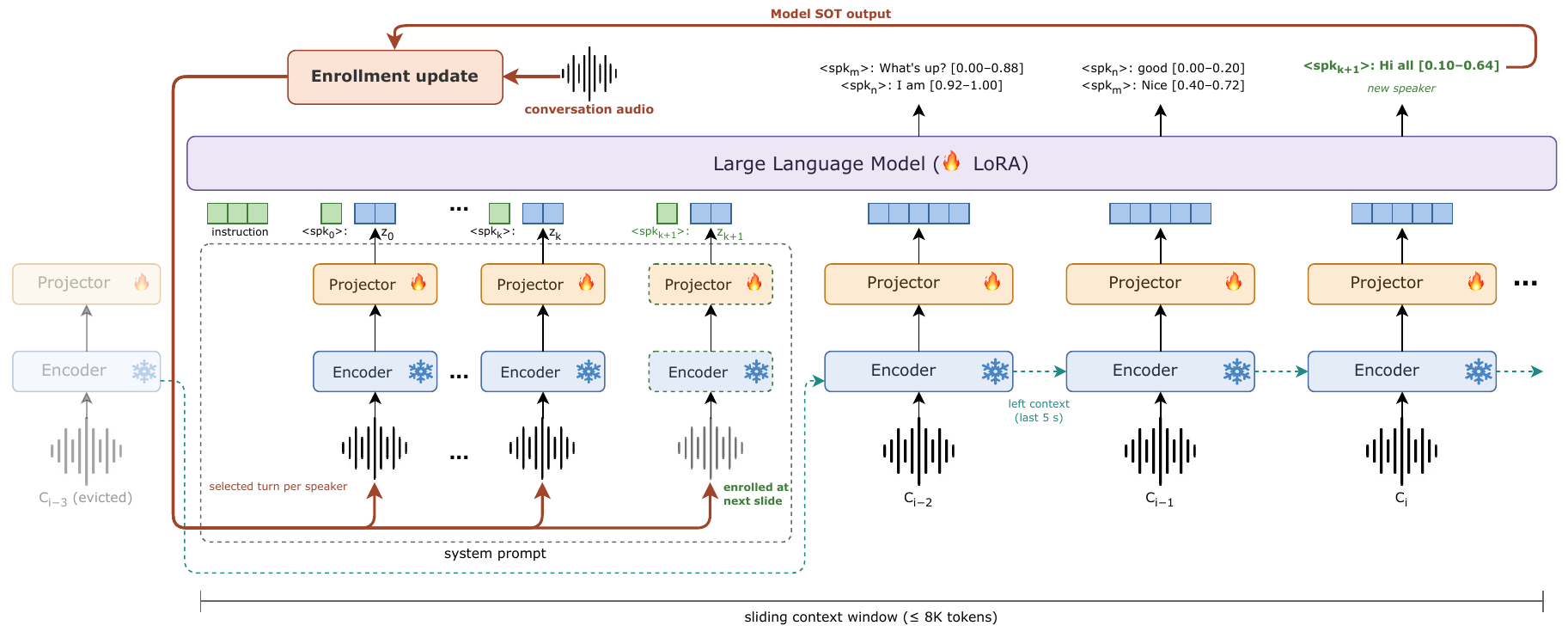}
    % \vspace{-2mm}
    \caption{SPARC architecture and streaming inference. Audio is consumed in fixed chunks; the encoder
carries a compact left context across chunk boundaries and the speech LLM decodes speaker-attributed text
chunk by chunk.}
% \vspace{-2mm}
    \label{fig:arch}
\end{figure*}

\section{Related Work}
\label{sec:related_word}

\paragraph{Long-form SA-ASR.}
Long-form SA-ASR has mostly been addressed with \emph{quasi} end-to-end formulations that relax the
streaming requirement. Transcribe-to-Diarize (T2D) \cite{kanda2022transcribe} first constructs the speaker inventory by
clustering speaker embeddings offline and then runs an attention-based encoder--decoder (AED) over short VAD segments. SLIDAR \cite{cornell2024one} likewise runs an AED on fixed-length segments and reconciles speakers post hoc by clustering model-generated speaker
representations. Both yield transcripts with attributions and timestamps, yet both depend on offline
segmentation and clustering, which precludes truly end-to-end streaming.
SE-DiCoW \cite{polok2026sedicow} conditions Whisper on speaker-activity masks from an external diarizer
and on a self-enrollment segment chosen from anywhere in the recording, then decodes the full recording
sequentially in 30\,s windows; both the diarizer and the enrollment search require the whole recording.
JEDIS-LLM \cite{shi2025train} instead uses a speech LLM trained on 15--20\,second segments together
with a speaker cache that carries identity across segments, the cache being derived by an external
forced-alignment module applied to model outputs. Although segment-wise processing is streamable, the
segments are decoded independently, so context fragmentation degrades SA-ASR accuracy; reliance on
offline VAD-based pre-segmentation for long-form audio limits streaming inference.
VibeVoice-ASR \cite{peng2026vibevoice} takes the opposite route, decoding up to 60 minutes of audio
offline in a single pass. This removes cross-segment reconciliation, but it is not streaming, and the
maximum audio duration is bounded by the model's context.

\paragraph{Serialized output training (SOT).}
Most E2E multi-speaker ASR and SA-ASR models emit a single output sequence through SOT \cite{kanda2020serialized}, and differ mainly in how overlapping speakers are serialized
(Figure~\ref{fig:sot}). \emph{Speaker-based} first-in-first-out (FIFO) SOT emits each speaker's entire
transcript before the next, ordered by first speaking time and separated by a speaker-change token;
\emph{utterance-based} FIFO orders utterances, i.e.\ speaker-homogeneous segments delimited by pauses,
by start time instead, so a speaker may recur
\cite{kanda2021investigation}; and token-level SOT (t-SOT) \cite{kanda2022streaming1} emits the words of
overlapping speakers in chronological order, marking each switch between speakers with a channel-change
token. Speaker-based FIFO models need the whole segment before decoding and are therefore
offline, whereas t-SOT is streamable by construction and was extended from \emph{speaker-agnostic} ASR to
SA-ASR through token-level speaker embeddings \cite{kanda2022streaming2}.
%SPARC instead streams utterance-based FIFO output chunk by chunk, enriched with utterance boundaries.

\paragraph{Streaming SA-ASR.}
Beyond t-SOT-based models, a further line builds on the Streaming Unmixing and Recognition Transducer (SURT) \cite{lu2021streaming1},
a single RNN-T that unmixes and recognizes jointly and is streaming by construction. First limited to short
mixtures and \emph{speaker-agnostic} ASR, it was extended to speaker identification \cite{lu2021streaming2}
and continuous meeting audio \mbox{\cite{raj2022continuous}}; speaker-prefixing SURT (SP-SURT) \cite{raj2024speaker}
adds relative attribution by prefixing each chunk with frames of previously seen speakers, but degrades
sharply from short-form to long-form evaluation. Recent approaches instead condition a separate ASR model on diarization outputs:
SSA~\cite{wang2025speaker} uses a streaming diarizer, Streaming Sortformer~\cite{medennikov2025streaming},
and conditions a streaming transducer on each identified speaker by running $N$ instances of it, reaching
the state of the art on LibriSpeechMix in both offline and streaming settings. Most recently, VibeVoice-ASR-Streaming
\cite{tu2026vibevoicestreaming} interleaves fixed audio chunks with speaker-attributed text in a speech LLM; unlike JEDIS-LLM it keeps the full history of earlier chunks in context, but because that history grows linearly with recording length, it supports only up to 8 minutes of audio.

% In contrast to all of the above, SPARC maintains speaker identity across an entire recording without an external speaker model or clustering stage, and it does so while decoding chunk-wise for streaming output.

\section{Method}

Figure~\ref{fig:arch} gives an overview of the SPARC architecture and of streaming inference; this section
describes both in detail.

\subsection{Streaming Multi-speaker Transcription}

\paragraph{Chunk-wise acoustic processing.}
Given a waveform $\mathbf{w}\in\mathbb{R}^{d s_r}$ of duration $d$ at $s_r=16$\,kHz, we emit
speaker-attributed transcriptions incrementally. We split $\mathbf{w}$ into $n$ contiguous
non-overlapping chunks $[\mathbf{C}_1,\ldots,\mathbf{C}_n]$ with $\sum_i d_i = d$, and encode each at
frame rate $f_r=25$\,Hz. To preserve continuity across boundaries, the acoustic encoder is conditioned on a
compact left context covering the last $\delta=5$\,s of audio before $\mathbf{C}_i$, which may span
several previous chunks:
\begin{align*}
\mathbf{X}_i &= \mathrm{Encoder}\bigl(\mathbf{C}_i \mid \mathbf{X}_{<i}^{\mathrm{ctx}}\bigr),
\end{align*}
with $\mathbf{X}_i\in\mathbb{R}^{d_i f_r\times d_{\mathrm{enc}}}$,
$\mathbf{X}_{<i}^{\mathrm{ctx}}\in\mathbb{R}^{\delta f_r\times d_{\mathrm{enc}}}$ and
$\mathbf{X}_{<1}^{\mathrm{ctx}}=\mathbf{0}$. Only this fixed-size context is carried forward, so
streaming costs neither redundant computation nor a growing acoustic history.

\paragraph{Utterance representation.}
A chunk $\mathbf{C}_i$ may contain speech from several speakers. We represent its content as a sequence of
utterances $\mathbf{U}_i=[\mathbf{U}_i^{1},\ldots,\mathbf{U}_i^{L}]$ ordered by onset, which removes
permutation ambiguity. Each utterance is speaker-homogeneous, delimited by silences above a
threshold, and carries a speaker label, begin and end frames, and a transcription:
$\mathbf{U}_i^{j}=(s_i^{j}, b_i^{j}, e_i^{j}, \mathbf{T}_i^{j})$, where $b_i^{j}$ and $e_i^{j}$ are
frame indices relative to the start of $\mathbf{C}_i$. A word is assigned to the chunk in which it
ends, so an utterance crossing a chunk boundary is split between consecutive chunks.

\paragraph{Linearized streaming generation.}
Autoregressive decoding needs one token stream, so we serialize the utterance sequence: per utterance,
the speaker label, then the word tokens, then the begin and end frame markers. Let $\mathbf{Y}_i$ be the
stream for chunk $i$ and $\mathbf{Y}_{<i}$ the streams of earlier chunks. The speech LLM defines an
autoregressive distribution over stream tokens,
$q(y \mid \mathbf{X}_{\le i}, \mathbf{Y}_{<i}, \mathbf{Y}_i^{<m}) \approx
\mathbb{P}(y_i^{m}=y \mid \mathbf{X}_{\le i}, \mathbf{Y}_{<i}, \mathbf{Y}_i^{<m})$, where
$\mathbf{Y}_i^{<m}$ is the prefix of chunk $i$ before position $m$. Hats ($\hat{\cdot}$) denote model
outputs. For utterance $j$, with decoding history
$\hat{\mathcal{H}}=\{\mathbf{X}_{\le i}, \hat{\mathbf{Y}}_{<i}, \hat{\mathbf{U}}_i^{<j}\}$ and
$\hat{\mathbf{U}}_i^{<j}$ the utterances of chunk $i$ already emitted, the elements are generated as
\begin{align*}
\hat{s}   &\sim q(\cdot \mid \hat{\mathcal{H}}), &
\hat{t}^{k} &\sim q(\cdot \mid \hat{\mathcal{H}}, \hat{s}, \hat{\mathbf{T}}^{<k}), \\
\hat{b}   &\sim q(\cdot \mid \hat{\mathcal{H}}, \hat{s}, \hat{\mathbf{T}}), &
\hat{e}   &\sim q(\cdot \mid \hat{\mathcal{H}}, \hat{s}, \hat{\mathbf{T}}, \hat{b}),
\end{align*}
i.e.\ the fixed order $s\!\rightarrow\!\mathbf{T}\!\rightarrow\!b\!\rightarrow\!e$: the speaker label is
conditioned on the history alone, the transcription also on the speaker, and each boundary on
everything already emitted for that utterance. Training evaluates the same conditionals on ground-truth
histories (teacher forcing).
% Because $\mathcal{H}$ spans both acoustics and past output, linguistic and speaker context cross chunk boundaries through the encoder's left context and the decoder state alike.

\subsection{Streaming Inference on Continuous Audio}
\label{sec:cont_audio}

Decoding a long recording in a single pass would require an impractically large context: for instance, one hour of audio at a frame rate of 25\,Hz requires a context of over 100K tokens. The cost is prohibitive, as the key--value cache grows linearly
with sequence length, so compute, memory, and the prefill that determines time-to-first-token all grow with
elapsed time. A larger context window also buys less than its size suggests, on two counts:
usable context falls well short of nominal context~\cite{hsieh2024ruler}, and attention over a long context
is not uniform, being strongest for evidence near the beginning or end and weakest in the
middle~\cite{liu2024lost}. SPARC therefore decodes a long recording as a sequence of sliding windows over a
fixed 8K-token context. Audio arrives as fixed chunks $\mathbf{C}_1, \mathbf{C}_2, \dots$; once the context
window is full it slides forward, retaining only the most recent $N$ chunks and evicting everything older.

\paragraph{Online enrollment.} What a window cannot recover, once it slides, is speaker
\emph{identity}. Once the evidence that grounded a speaker label, say
$\langle\texttt{spk\_0}\rangle$, has been evicted, the next window has no way to know that its own
$\langle\texttt{spk\_0}\rangle$ denotes the same person. Independent windows would be locally consistent
but globally incoherent. SPARC closes the loop inside the stream: as each window is
decoded, the system selects one representative utterance per speaker $k$ and commits the corresponding
slice of encoder output as an enrollment vector $\mathbf{z}_k$, adding the enrollment set
$\mathcal{E} = \{(k, \mathbf{z}_k)\}$ to the system prompt of every subsequent window. Identity is thus
re-grounded from persisted evidence. $\mathcal{E}$ begins empty, so the first window decodes with no
enrollment at all, and grows by one entry each time a speaker is enrolled. Decoding of chunk $i$ of the recording is then conditioned on the retained context \emph{and}
$\mathcal{E}$:
\begin{align*}
  \hat{y}_i^{m} \sim
  q\!\left(
    y \mid
    \mathbf{X}_{i-N:i},\,
    \hat{\mathbf{Y}}_{i-N:i-1},\,
    \hat{\mathbf{Y}}_i^{<m},\,
    \mathcal{E}
  \right),
\end{align*}
where $\mathbf{X}_{i-N:i}$ are the acoustic frames of the $N$ retained past chunks together with the
current one, $\hat{\mathbf{Y}}_{i-N:i-1}$ the text already decoded for those past chunks, and
$\hat{\mathbf{Y}}_i^{<m}$ the tokens emitted so far within chunk $i$.

Which utterance becomes the reference matters considerably: a reference contaminated by a backchannel or by
overlapping speech mislabels that speaker for as long as it is in use. At each slide the candidate pool of
every speaker label is extended with the turns just decoded; candidates that are too short or overlapped by
another speaker are discarded, and the \emph{medoid} of those remaining becomes the enrollment. A speaker
for whom no candidate yet qualifies stays unenrolled and is reconsidered at the next slide. Because early
enrollments are drawn from few candidates, an enrolled speaker's reference is also updated when a
better-quality candidate of the same voice emerges later in the recording, so enrollment improves as
evidence accumulates while the speaker's label is unchanged. Appendix~\ref{app:enroll_impl} gives the
construction and thresholds.

\subsection{Large-Scale Synthetic Training Data}
\label{sec:pretraining_data}

We prepare two sets of simulated multi-speaker synthetic training data:

\paragraph{Non-streaming mixtures.}
For the first set, we leverage the Yodas-Granary~\cite{rao2025granary,li2023yodas} dataset and simulate multi-speaker recordings following a methodology similar to~\cite{kanda2021large}. For each mixture, 2–4 single-speaker utterances are randomly selected and sequentially placed on a shared timeline. The first utterance starts at time zero, while subsequent utterances are assigned start times based on an overlap duration sampled from a bounded log-normal distribution, allowing both partial overlap and conversational gaps. The signals are combined via waveform superposition and the resulting start–end timestamps are recorded as speaker activity annotations. As this set is used only for non-streaming transcription, we discard mixtures longer than the encoder's 30\,s maximum chunk, leaving about 65k hours of simulated multi-speaker audio.

\paragraph{Streaming mixtures.}
For the second set, we simulate streaming multi-speaker audio using word-time aligned corpora from Common Voice~\cite{ardila2020common}, Multilingual LibriSpeech~\cite{pratap2020mls}, and VoxPopuli~\cite{wang2021voxpopuli}. For each example, 2–8 utterances are randomly sampled, and each utterance is segmented into smaller chunks to emulate multiple turns from the same speaker while preserving temporal order. We generate word-level time alignments using the Montreal Forced Aligner (MFA) \cite{mcauliffe2017montreal} and use it to partition transcriptions for each segmented audio chunk. The turns are then interleaved to form a conversational timeline. This produces approximately 50k hours of training data.

\subsection{Multi-Task Training}
\label{sec:multi_task}

\begin{figure}[t]  % Use figure* for spanning both columns
    \centering
    \includegraphics[width=0.48\textwidth, keepaspectratio]{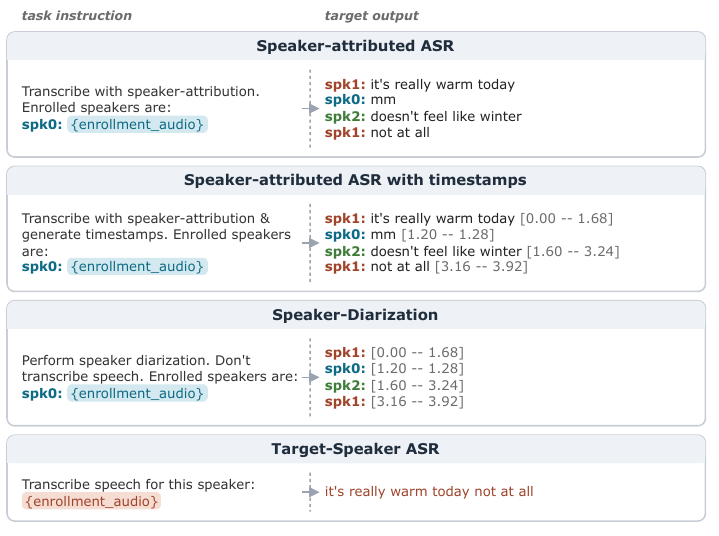}
    \caption{The four multi-task training tasks for the same training instance. Left: the task instruction. Right: the
target output.}
    \label{fig:multitask}
% \vspace{-1mm}
\end{figure}

SPARC's primary task is to produce speaker-attributed transcription with utterance-level timestamps. Under
that objective alone, three abilities, transcribing overlapped speech, separating speakers, and localizing
turns, are supervised only jointly. We therefore also train on tasks adjacent
to the target task or strict subsets of it, so that each ability also receives direct
supervision (Figure~\ref{fig:multitask}).
A second requirement comes from inference. Streaming inference on continuous audio
(Section~\ref{sec:cont_audio}) presents a \emph{partially} enrolled speaker set: early windows have no
enrollment, later ones have enrollments only for speakers already seen. Training on fully enrolled or
fully unenrolled prompts alone would leave inference permanently out of distribution, so per training example we
enroll a random subset of speakers, from none to all. This also makes the labeling policy learnable:
enrolled speakers take $\texttt{spk\_0},\ldots,\texttt{spk\_K}$ in the order their enrollments appear in
the prompt, and unenrolled speakers continue from $\texttt{spk\_\{K+1\}}$ in order of first appearance.
This policy lets a label denote the same speaker across window boundaries.
%a speaker who was unenrolled and becomes enrolled changes index \emph{predictably} rather than arbitrarily.

\section{Experimental Setup}

\subsection{Architectural Details}

We trained a Conformer-based \cite{gulati2020conformer} acoustic encoder to operate under variable lookback and lookahead constraints following the approach of \cite{swietojanski2023variable, male2025durep}. This enables block-wise attention during inference on variable-sized chunks. All convolutional operations in the encoder are causal, while future context is exclusively provided through self-attention layers. The encoder operates at a frame rate of 25\,Hz. Encoder embeddings are projected into the input embedding space of the language model (2560 dimensions) using a two-layer linear projection network with nonlinear activation \cite{fathullah2024prompting, pandey2025sift}.
As the backbone LLM, we adopt \emph{Qwen3-4B-Instruct-2507} \cite{yang2025qwen3}.

\subsection{Training Protocol}
\label{sec:training}

% \textbf{Encoder Pre-training.}
% The acoustic encoder is first pre-trained on large-scale unlabeled speech corpora using the BEST-RQ self-supervised learning framework, which discretizes continuous acoustic features via residual vector quantization and optimizes masked prediction objectives. The encoder is then fine-tuned using supervised ASR data by attaching a CTC-based decoder head. The CTC decoder is discarded after convergence.
% During fine-tuning, we employ a variable attention masking strategy in which the past and future attention spans are randomly sampled on a per-frame basis. This effectively simulates block-wise attention with variable chunk sizes, enabling the model to learn flexible temporal context aggregation suitable for chunk-wise streaming inference.
% \vspace{2mm}
% \\
In all training stages the acoustic encoder is frozen and the projection layers remain trainable. In SFT and DPO the LLM is adapted with low-rank adaptation (LoRA) \cite{hu2021lora} of rank $r=16$, approximately 74M trainable parameters, whereas PT updates it without LoRA. All models are trained on 64 H100 GPUs.
\vspace{1mm}
\\
\textbf{Pre-Training (PT).}
The system is first trained on the ASR task alone for 50K steps with a global batch size (GBS) of 256, with only the projection layer trainable, to stabilize the acoustic-to-text alignment. We then add the multi-speaker tasks from Section~\ref{sec:multi_task} and continue joint optimization for a further 100K steps. No enrollment is used at this stage, so we use all these tasks except target-speaker ASR, which requires one.
This stage runs entirely in non-streaming mode, each training chunk spanning the whole audio segment; we therefore keep only samples shorter than 30 seconds.
For multi-speaker task training, we use only the non-streaming mixture of the synthetic corpus constructed as described in Section~\ref{sec:pretraining_data}.
\vspace{1mm}
\\
\textbf{Supervised Fine-tuning (SFT).} 
In the SFT stage we adapt the model to streaming conditions, training on the streaming mixture of the synthetic corpus from Section~\ref{sec:pretraining_data} (2--8 speakers per example) together with two real-world datasets: the AMI corpus (both IHM-Mix and SDM, 162 hours in total, 3--5 speakers per session) \cite{carletta2005ami} and the Fisher conversational speech dataset (1920 hours, 2 speakers) \cite{cieri2004fisher}.
Chunk lengths are sampled uniformly from 1 to 30\,s so the model generalizes
across chunk sizes, and word alignments come from MFA where not already available. Multi-task training
continues as in PT, and long audio recordings are segmented to fit the 8K-token budget. Enrollment audio is never
taken from the segment being transcribed: for each enrolled speaker we draw a \emph{non-overlapping}
region of that speaker's speech from a different segment of the same recording. SFT uses a peak learning
rate of $10^{-4}$ with 1,000 warm-up steps and a batch of 256 examples.
\vspace{1mm}
\\
\textbf{Direct Preference Optimization (DPO).}
SFT is teacher-forced on ground-truth histories, whereas continuous inference conditions each window on
the model's \emph{own} earlier output and on an enrollment set built from its own predictions. The errors
that matter in long-form decoding are therefore ones SFT never sees. We use DPO~\cite{rafailov2023direct}
to target this gap, since its preference pairs can be drawn from the model's behavior in the deployed
regime. We run the SFT model in the continuous-inference configuration of Section~\ref{sec:cont_audio} over the AMI and Fisher training partitions at several chunk sizes, taking its serialized per-chunk output as the \emph{rejected} response and the ground-truth serialization as the \emph{chosen} one. The per-sequence log-probability is summed over the loss-bearing tokens of \emph{all} chunks in a training segment that fits within the 8K-token context. We train DPO on only the SA-ASR-with-timestamps task, with $\beta=0.1$, a batch of 32 preference pairs, a peak learning rate of $10^{-7}$ with 100 warm-up steps, and up to 2K optimizer steps (details in Appendix~\ref{app:dpo}).

\subsection{Evaluation Setup}

\noindent\textbf{Protocols.}
Two evaluation protocols are followed in the SA-ASR literature, which we refer to as \emph{short-form} and
\emph{long-form} evaluation (also local and global evaluation). Short-form evaluation is by far the more
common, because a full meeting recording in datasets such as AMI is far longer than what most SA-ASR models
are trained on; the recording is therefore partitioned into segments, each decoded independently, and
metrics are micro-averaged over segments. Long-form evaluation instead treats the whole recording as a
single evaluation instance. This is the harder setting, because the model must keep speaker labels
consistent across the entire recording (see Appendix~\ref{app:protocol} for details).

\vspace{1.0mm}
\noindent\textbf{Datasets.}
We evaluate on AMI IHM-Mix and AMI SDM (multi-party meetings, 3--5 speakers, ${\sim}9$\,h each,
recordings of 10--50 minutes), and LibriSpeechMix (simulated mixtures with controlled overlap and offsets) \cite{kanda2020serialized} for short-form evaluation. On AMI we use the \emph{utterance-group} protocol of~\cite{kanda2021large} as the default segmentation; LibriSpeechMix examples are short enough to need none. For long-form evaluations, we utilize AMI and Fisher (two-speaker
telephone conversations). For Fisher we use the train/test partition of \citet{wang2024diarizationlm}.

\vspace{1.0mm}
\noindent\textbf{Metrics.}
This work targets \emph{relative} attribution, where no speaker inventory is supplied. Our primary metric is therefore cpWER, which concatenates
reference and hypothesis text per speaker and scores under the optimal speaker permutation, and so does not
require the hypothesis to name which speaker is which. We additionally report WDER where prior work does. Definitions and scoring details are in Appendix~\ref{app:metrics}.

\vspace{1.0mm}
\noindent\textbf{Inference.}
We decode at several chunk sizes up to 30\,s, the largest the model supports, and write
\emph{SPARC-\{c\}s} for the SFT model with a $c$-second acoustic chunk and \emph{SPARC-DPO-\{c\}s} for the
DPO model. In short-form evaluation each segment, together with its generated output, fits within the
8K-token budget and is decoded in a single pass. Long-form evaluation uses the sliding-window inference and
online enrollment of Section~\ref{sec:cont_audio}, with an 8K-token context that retains the two most
recent past chunks when it slides. We use beam search with a beam size of 2, and normalize references and
hypotheses with Whisper's English text normalizer~\cite{radford2023whisper} before scoring.

\begin{table*}[!t]
\centering
\small

% ---------- Left ----------
\begin{minipage}{0.49\textwidth}
\centering
\setlength{\tabcolsep}{1.5pt}
\begin{tabular}{@{}l c c cc@{}}
\toprule
\textbf{Model} & \textbf{Str.} & \textbf{Seg.} &
\textbf{IHM-Mix} & \textbf{SDM} \\
\midrule
Conformer-AED PT~\citeyearpar{kanda2021large} & \xmark & Utt-group & 14.9 & 21.2 \\
MT-Whisper-large~\citeyearpar{li2023adapting} & \xmark & Utt-group & NA & 21.4 \\
WavLM-AED~\citeyearpar{shi2024advancing} & \xmark & Utt-group & NA & 24.1 \\
WavLM-Vicuna~\citeyearpar{shi2024advancing} & \xmark & Utt-group & NA & 21.0 \\
WavLM-BART~\citeyearpar{nguyen2024synthetic} & \xmark & Utt-group & 14.0 & 19.5 \\
% SE-DiCoW~\citeyearpar{polok2026sedicow} & \xmark & 30s & 15.3 & 18.5 \\
Sortformer-Canary~\citeyearpar{park2024sortformer} & \xmark & 90s & 26.7 & NA \\
Meta-Cat~\citeyearpar{wang2025meta} & \xmark & 90s & 22.8 & NA \\
JEDIS-LLM~\citeyearpar{shi2025train} & \xmark & 10-20s & 23.1 & NA \\
SPARC-30s$^\dagger$ (ours) & \xmark & Utt-group & \textbf{12.3} & \textbf{17.9} \\
\midrule
SP-SURT~\citeyearpar{raj2024speaker} & \cmark & Utt-group & 42.9 & 50.3 \\
% MT-Parakeet~\citeyearpar{nvidia2025multitalkerparakeet} & \cmark & 90s & 21.3 & 37.4 \\  % dropped for arXiv: likely not short-form
% Azure CT$^\ddagger$ & \cmark & 480s & 31.9 & 41.4 \\
% Google STT$^\ddagger$ & \cmark & 480s & 40.2 & 46.7 \\
VibeVoice-ASR-Str.~\citeyearpar{tu2026vibevoicestreaming} & \cmark & 480s & 27.5 & 39.0 \\
SPARC-4s (ours) & \cmark & Utt-group & 16.8 & 22.8 \\
SPARC-8s (ours) & \cmark & Utt-group & \textbf{14.6} & \textbf{20.1} \\
\bottomrule
\end{tabular}
% \captionof{subtable}{AMI results grouped by segment type.}
% \label{tab:ami}
\end{minipage}
\hfill
% ---------- Right ----------
\begin{minipage}{0.49\textwidth}
\centering
\setlength{\tabcolsep}{5pt}
\begin{tabular}{@{}l c cc@{}}
\toprule
\multirow{2}{*}{\textbf{Model}} & \multirow{2}{*}{\textbf{Str.}} &
\multicolumn{2}{c}{\textbf{LibriSpeechMix}} \\
\cmidrule(lr){3-4}
 &  & 2spk & 3spk \\
\midrule
MT-LLM~\citeyearpar{meng2025mtllm} & \xmark & 5.2 & 10.2 \\
MT-Whisper-L~\citeyearpar{li2023adapting} & \xmark & 3.4 & 6.8 \\
SSA~\citeyearpar{wang2025speaker} & \xmark & \textbf{2.8} & \textbf{5.0} \\
SPARC-30s$^\dagger$ (ours) & \xmark & 3.8 & 8.8 \\
\midrule
SURIT~\citeyearpar{lu2021streaming2} & \cmark & 10.1 & NA \\
Transformer-SURT~\citeyearpar{lu2022endpoint} & \cmark & 9.1 & NA \\
PIT-MS-RNN-T~\citeyearpar{sklyar2021multiturn} & \cmark & 8.8 & NA \\
t-SOT TT-36~\citeyearpar{kanda2022streaming1} & \cmark & 6.2 & NA \\
SSA Str. 160\,ms~\citeyearpar{wang2025speaker} & \cmark & 7.8 & 15.7 \\
SSA Str. 2.72\,s~\citeyearpar{wang2025speaker} & \cmark & \textbf{4.9} & \textbf{8.1} \\
SPARC-4s (ours) & \cmark & 11.2 & 18.2 \\
SPARC-8s (ours) & \cmark & 6.8 & 13.3 \\
\bottomrule
\end{tabular}
% \captionof{subtable}{LibriSpeechMix results (2- and 3-speaker mixtures).}
% \label{tab:librispeech}
\end{minipage}
% \vspace{-1mm}
\caption{Short-form cpWER (\%) on AMI (left) and LibriSpeechMix (right). ``Str.'': streaming;
``Seg.'': segmentation; NA: not reported. $^\dagger$\emph{SPARC-30s} is listed as
non-streaming because the vast majority of test segments are shorter than 30\,s and thus seen whole. For AMI we list only the strongest reported systems;
Appendix~\ref{app:ami_baselines} gives the remainder.}
\label{tab:short_form}
% \vspace{-1mm}
\end{table*}

%Every LibriSpeechMix system shown performs \emph{relative} attribution; systems performing \emph{absolute} attribution from supplied speaker profiles are reported separately in Appendix~\ref{app:lsmix_abs}.

\begin{table}[t]
\centering
\small
\setlength{\tabcolsep}{3.5pt}
\begin{tabular}{@{}l c cc@{}}
\toprule
\multirow{2}{*}{\textbf{Model}} &
\multirow{2}{*}{\textbf{Str.}} &
\multicolumn{2}{c}{\textbf{cpWER (\%)}} \\
\cmidrule(lr){3-4}
 &  & IHM-Mix & SDM \\
\midrule
T2D~\citeyearpar{kanda2022transcribe} & \xmark & 16.4 & 24.9 \\
SLIDAR~\citeyearpar{cornell2024one} & \xmark & 15.6 & 24.5 \\
SE-DiCoW$^\ddagger$~\citeyearpar{polok2026sedicow} & \xmark & \textbf{15.3} & \textbf{18.5} \\
VibeVoice-ASR~\citeyearpar{peng2026vibevoice} & \xmark & 20.4 & 28.8 \\
\midrule
SP-SURT~\citeyearpar{raj2024speaker} & \cmark & 82.8 & 83.9 \\
SPARC-DPO-4s (ours) & \cmark & 36.0 & 50.6 \\
SPARC-DPO-8s (ours) & \cmark & 31.9 & 44.7 \\
SPARC-DPO-30s (ours) & \cmark & \textbf{28.9} & \textbf{40.9} \\
\bottomrule
\end{tabular}
\caption{Long-form cpWER on AMI. ``Str.'': streaming. $^\ddagger$tcpWER with a 5\,s collar.}
\label{tab:long_form_ami}
% \vspace{-1mm}
\end{table}

\begin{table}[t]
\centering
\small
\setlength{\tabcolsep}{6pt}
% CH109 numbers omitted for space; retained here for future reference (cpWER / WDER):
%   DiarizationLM  (non-streaming) 20.22 / 4.25
%   JEDIS-LLM      (non-streaming) 19.03 / 2.48
%   JEDIS-LLM      (streaming)     19.09 / 2.54
%   SPARC-30s      (non-streaming) TBD / TBD
%   SPARC-4s       (streaming)     TBD / TBD
\begin{tabular}{@{}l c cc@{}}
\toprule
\textbf{Model} & \textbf{Str.} & \textbf{cpWER} & \textbf{WDER} \\
\midrule
DiarizationLM~\citeyearpar{wang2024diarizationlm} & \xmark & 16.93 & 2.37 \\
JEDIS-LLM~\citeyearpar{shi2025train} & \xmark & 15.03 & 2.06 \\
VibeVoice-ASR$^\dagger$~\citeyearpar{peng2026vibevoice} & \xmark & 25.03 & NA \\
G-STAR~\citeyearpar{peng2026gstar} & \xmark & 16.44 & NA \\
\midrule
JEDIS-LLM (10s)~\citeyearpar{shi2025train} & \cmark & 16.60 & 2.35 \\
SPARC-DPO-4s (ours) & \cmark & 18.60 & 3.12 \\
SPARC-DPO-8s (ours) & \cmark & 17.36 & 2.53 \\
SPARC-DPO-10s (ours) & \cmark & 15.71 & 1.82 \\
SPARC-DPO-30s (ours) & \cmark & \textbf{14.12} & \textbf{1.56} \\
\bottomrule
\end{tabular}
\caption{Long-form cpWER and WDER (\%) on Fisher. ``Str.'': streaming; NA: not reported.
$^\dagger$As reported by G-STAR~\cite{peng2026gstar}.}
\label{tab:long_form_fisher}
% \vspace{-1mm}
\end{table}

\section{Results}
\label{sec:results}

\subsection{Short-form Evaluation}
Table~\ref{tab:short_form} compares SPARC with the strongest previously reported short-form systems. On
AMI with utterance-group segmentation, \emph{SPARC-30s} sets a new state of the art (as of September 2026) on both IHM-Mix (12.3\% vs.\ 14.0\%) and SDM
(17.9\% vs.\ 19.5\%). This is achieved by one model, fine-tuned jointly on multiple real and synthetic datasets, whereas most prior systems are fine-tuned separately for each target dataset. Because the
vast majority of AMI utterance groups, and of LibriSpeechMix mixtures, are shorter than 30\,s, the 30\,s
setting sees the vast majority of test instances whole and is in effect an offline evaluation. cpWER improves
monotonically with chunk length as longer chunks
give the encoder and the LLM more right context. The streaming variants
\emph{SPARC-4s} and \emph{SPARC-8s} remain strong: \emph{SPARC-4s} already improves on every prior streaming result on AMI, and \emph{SPARC-8s} comes within
0.6 points of the best prior offline system on IHM-Mix.
On LibriSpeechMix, SPARC trails the state of the art, which comes from systems trained only on
LibriSpeech-derived data. \emph{SPARC-30s} (3.8\% and 8.8\% on 2- and
3-speaker mixtures) falls behind offline SSA~\cite{wang2025speaker} (2.8\% and 5.0\%); among streaming systems, the low-latency \emph{SPARC-8s} (6.8\% and 13.3\%) improves on streaming SSA at 160\,ms
latency but not on SSA at 2.72\,s. Unlike SSA, which also relies on a separately trained diarization model,
SPARC is a single model evaluated without LibriSpeechMix-specific adaptation.
Finally, short-form AMI cpWER depends strongly on segmentation, which determines how many speakers share a scoring unit. Utterance groups are the most widely used partition and our default, but there is no single standard construction and much prior work segments differently, so a reported AMI cpWER is interpretable only alongside the speaker-count distribution its segmentation induces (Appendix~\ref{app:ami_flavours}). 

\subsection{Long-form Evaluation}
Tables~\ref{tab:long_form_ami} and~\ref{tab:long_form_fisher} report long-form results on AMI and Fisher
respectively, where each full recording is scored as a single instance.
This setting is reported far less often, and almost all comparable systems are offline; we include the best
prior results we are aware of under the same protocol. The only end-to-end streaming AMI baseline we know of that
decodes full-length meetings, SP-SURT~\cite{raj2024speaker}, which like SPARC processes continuous audio of
arbitrary length chunk by chunk, reports cpWER above 80\%. JEDIS-LLM~\cite{shi2025train}, also chunk-wise streaming, reports Fisher with chunks up
to 10\,s, but runs an offline Silero VAD~\cite{SileroVAD} first to exclude non-speech, which can flatter
the metric.
Streaming long-form inference is harder because speaker labels must stay consistent without buying that
consistency with latency, which is why prior work is so sparse. SPARC nonetheless reaches a usable long-form
cpWER on full-length AMI meetings with a single end-to-end model, without an external diarizer or clustering stage.
Both low-latency streaming variants, \emph{SPARC-DPO-4s} (36.0\% and 50.6\%) and \emph{SPARC-DPO-8s}
(31.9\% and 44.7\%), are substantially better than the previous end-to-end streaming system. On Fisher, \emph{SPARC-DPO-30s}
outperforms the strongest offline systems G-STAR~\cite{peng2026gstar}, JEDIS-LLM~\cite{shi2025train}, and
the two-pass DiarizationLM~\cite{wang2024diarizationlm}, while operating as a
streaming system. At a matched 10\,s chunk, \emph{SPARC-DPO-10s} also outperforms streaming JEDIS-LLM
(15.71\% vs.\ 16.60\% cpWER, 1.82\% vs.\ 2.35\% WDER).

\subsection{Streaming Latency}
\label{sec:latency}

We report \emph{word latency}, the metric most relevant to live-transcription applications on long
continuous audio. It is the delay between the acoustic end of a word and the availability of its
transcription. It decomposes into the wait for the current chunk to be finalized plus the language-model
prefill and decoding cost,
\begin{equation}
\mathcal{L}(w) = \Delta^{\mathrm{chunk}}_w + T_{\mathrm{enc}} + \mathrm{TTFT} + (N_w\!-\!1)\,\mathrm{TPOT}
\label{eq:word_latency}
\end{equation}
where $\Delta^{\mathrm{chunk}}_w$ is the remaining time until the chunk containing $w$ closes,
$T_{\mathrm{enc}}$ is the encoder latency, taken as a constant 30\,ms for the streaming encoder, TTFT
(time to first token) is the prefill latency, TPOT (time per output token) is the per-token decoding
latency~\cite{kwon2023efficient}, and $N_w$ is the number of tokens emitted in that chunk up to and
including $w$. This analytical latency serves to characterize and compare SPARC's operating points;
Appendix~\ref{app:latency_meas} gives details.
Table~\ref{tab:latency} shows that latency is dominated by chunk accumulation time (the wait for a word's
chunk to close) rather than by inference. At a 4\,s chunk the chunk term contributes 1.73\,s of the 1.97\,s median, while the
language-model term grows only from 0.15\,s to 0.37\,s as the chunk grows from 2\,s to 8\,s. The operating point is therefore set by the chunking
policy rather than by the model, and it is insensitive to serving load: doubling it from 4 to 8 queries per second (QPS) shifts
the medians by under 0.15\,s at every chunk size. Because $\Delta^{\mathrm{chunk}}$ is approximately uniform
on $[0,c)$, the p99 values approach the chunk length itself.

% This makes the chunk length a genuine design dial rather than an implementation detail. It also explains why the 30\,s setting is not a practical operating point, though for a subtler reason than the medians alone suggest: at 7.32\,s its median is only about twice the 8\,s setting, because the median utterance group is 4.49\,s long, so a 30\,s chunk usually terminates at the end of the group rather than at 30\,s. The tail is where it fails, p90 rises to 17.70\,s and p99 to 25.50\,s, over three times the 8\,s figures, and the median is itself an artifact of the short-form protocol. On genuinely continuous audio a 30\,s chunk always fills, so $\Delta^{\mathrm{chunk}}$ becomes approximately uniform on $[0,30)$ and the median would approach 15\,s. The 8\,s chunk is the point we would deploy: within 2.3 points of the best cpWER on IHM-Mix at roughly a quarter of the median delay and a third of the tail.

\begin{table}[t]
\centering
\small
\setlength{\tabcolsep}{3pt}
\begin{tabular}{@{}c c cc ccc@{}}
\toprule
\multirow{2}{*}{\shortstack{\textbf{Chunk}\\\textbf{Length}}} &
\multirow{2}{*}{\textbf{QPS}} &
\multirow{2}{*}{\shortstack{\textbf{TTFT}\\\textbf{(ms)}}} &
\multirow{2}{*}{\shortstack{\textbf{TPOT}\\\textbf{(ms)}}} &
\multicolumn{3}{c}{\textbf{Word Latency (s)}} \\
\cmidrule(lr){5-7}
 &  &  &  & p50 & p90 & p99 \\
\midrule
\multirow{2}{*}{2s}
 & 4 & 38.7 & 7.95  & 1.08 & 1.87 & 2.07 \\
 & 8 & 66.9 & 11.97 & 1.15 & 1.94 & 2.13 \\
\midrule
\multirow{2}{*}{4s}
 & 4 & 38.7 & 7.95  & 1.97 & 3.62 & 4.03 \\
 & 8 & 66.9 & 11.97 & 2.06 & 3.69 & 4.09 \\
\midrule
\multirow{2}{*}{8s}
 & 4 & 38.7 & 7.95  & 3.49 & 6.97 & 7.93 \\
 & 8 & 66.9 & 11.97 & 3.62 & 7.05 & 7.99 \\
\midrule
\multirow{2}{*}{30s}
 & 4 & 38.7 & 7.95  & 12.54 & 25.10 & 29.81 \\
 & 8 & 66.9 & 11.97 & 12.86 & 25.21 & 29.88 \\
\bottomrule
\end{tabular}
% \vspace{-1mm}
\caption{Streaming latency by chunk length and load on the AMI dataset. TTFT and TPOT are published p50 values for Qwen3-4B on
vLLM~0.24 on a single NVIDIA RTX 5090 GPU~\cite{pegainfer2026qwen3_4b}.}
\label{tab:latency}
% \vspace{-1mm}
\end{table}

\begin{table}[t]
\centering
\small
\setlength{\tabcolsep}{4pt}
\begin{tabular}{@{}l ccc@{}}
\toprule
\textbf{Setup} & \textbf{IHM-Mix} & \textbf{SDM} & \textbf{Fisher} \\
\midrule
SPARC-DPO-30s (default) & 28.9 & 40.9 & 14.12 \\
\quad oracle enrollment          & 24.0 & 35.3 & 14.03 \\
\quad first-eligible            & 50.4 & 63.9 & 14.47 \\
SPARC-30s (SFT)         & 36.4 & 44.2 & 15.30 \\
\bottomrule
\end{tabular}
% \vspace{-1mm}
\caption{Long-form ablation on AMI and Fisher reporting cpWER (\%). The first three rows vary only how enrollment is constructed at inference.
% \emph{Oracle}: enrollment taken from the reference. \emph{First-eligible}: the earliest segment clearing a 3\,s duration threshold, with no overlap filter or medoid selection.
}
\label{tab:long_form_ablation}
% \vspace{-1mm}
\end{table}

\begin{table}[t]
\centering
\small
\setlength{\tabcolsep}{4pt}
\begin{tabular}{@{}l ccc@{}}
\toprule
\textbf{Setup} & \textbf{IHM-Mix} & \textbf{SDM} & \textbf{LSMix-3spk} \\
\midrule
SPARC-30s (full)        & 12.3 & 17.9 & 8.8 \\
\quad -- MTT            & 13.0 & 18.4 & 9.4 \\
\quad -- synthetic data & 15.8 & 21.6 & 19.2 \\
% \quad -- both          & 17.6 & 23.7 & -- \\
\bottomrule
\end{tabular}
% \vspace{-1mm}
\caption{Training-ingredient ablation, cpWER (\%) at 30\,s chunks: AMI with utterance-group
segmentation, and 3-speaker LibriSpeechMix. ``--'' denotes training without the ingredient: the synthetic
corpus (Section~\ref{sec:pretraining_data}) or multi-task training (MTT, Section~\ref{sec:multi_task}).}
\label{tab:ablation_mtt}
% \vspace{-1mm}
\end{table}

\subsection{Ablation Studies}
Table~\ref{tab:long_form_ablation} presents an ablation focused on what makes long-form inference hard for a streaming system. On AMI, varying only how enrollment is chosen moves cpWER considerably further than any modeling change we made.
\emph{Oracle} enrollment recovers 4.9 points on IHM-Mix (to 24.0) and 5.6 on SDM (to 35.3).
Conversely, simply taking the \emph{first-eligible} segment above a 3\,s threshold costs 21.5 points on IHM-Mix (50.4) and 23.0 on SDM (63.9), because the first long-enough thing a speaker says is often contaminated by overlap or unrepresentative of the voice.
Fisher, with two speakers and long turns, is largely insensitive to the enrollment choice: all variants lie within 0.5 points of each other.
DPO improves cpWER over SFT on every set, suggesting it helps the model apply the labeling policy (Section~\ref{sec:multi_task}), which hinges on a decision it can get wrong: whether a voice belongs to the enrolled set, and if not, continuing from $\texttt{spk\_\{K+1\}}$.

Table~\ref{tab:ablation_mtt} separates the two training ingredients, the large-scale synthetic
multi-speaker corpus and multi-task training. On AMI, SPARC still surpasses the previous state of the art  without multi-task
training (13.0\,\% on IHM-Mix, 18.4\,\% on SDM), but falls behind it without the synthetic corpus (15.8\,\% and
21.6\,\%). The synthetic corpus is thus the more important ingredient, reducing cpWER by 22\,\% relative on
IHM-Mix, 17\,\% on SDM and 54\,\% on 3-speaker LibriSpeechMix.

\section{Conclusions}
We presented SPARC, an end-to-end streaming SA-ASR framework for continuous audio. SPARC decodes audio chunk by chunk into a single stream of speaker labels, words and time boundaries, and maintains speaker
identity over recordings of arbitrary length through online enrollment derived from its own outputs; the
chunk length provides a single parameter for trading accuracy against latency. At low latency,
SPARC more than halves the cpWER of the previous end-to-end streaming system on
full-length AMI recordings (31.9\% on IHM-Mix with 8\,s chunks). It also outperforms the strongest offline systems on Fisher and sets a new
state of the art on utterance-group short-form AMI. Our analyses show that simulated multi-speaker data contributes
most, and that on long recordings speaker attribution rather than recognition
dominates the error, making enrollment selection and DPO particularly effective. As AMI cpWER depends
strongly on segmentation, we recommend reporting the protocol alongside the metric.

\section*{Limitations}
While SPARC substantially improves on previous streaming systems on full-length recordings, its cpWER there
remains well above its short-form cpWER. Our ablations locate most of that gap in speaker mis-labeling
rather than in recognition, and two directions follow. The first is a better enrollment signal under the
streaming constraint: oracle enrollment still recovers several points on AMI, most of all on far-field
audio. The second is simplifying the labeling policy itself, for
instance by separating the label spaces of enrolled and unenrolled speakers so that a speaker becoming
enrolled does not change its index.

Our latency figures are analytical rather than end-to-end wall-clock measurements. They combine
ground-truth word timings, the chunk layout used at inference, and TTFT/TPOT measured for a served
Qwen3-4B endpoint, and they assume a real-time factor (RTF) below one so that no inter-chunk queueing
occurs (we verified that the RTF is well below one, so decoding keeps pace with the incoming audio). Deployed latency will additionally include audio capture, network transport, and any
batching applied by the serving stack.

\bibliography{custom}

\newpage

\appendix

\section{Enrollment construction}
\label{app:enroll_impl}
This appendix gives the construction deferred from Section~\ref{sec:cont_audio}.

\paragraph{Enrollment vector.} Let $\mathbf{U}_k^{\star} = (k, b_k, e_k, \mathbf{T}_k)$ be the selected
representative utterance for speaker $k$, with predicted start and end $b_k, e_k$, and let
$\mathbf{X}_i \in \mathbb{R}^{d_i f_r \times d_{\mathrm{enc}}}$ be the encoder output for the chunk
$\mathbf{C}_i$ containing it. The enrollment vector is the corresponding slice of that output,
\[
  \mathcal{E}_k = (k, \mathbf{z}_k), \qquad \mathbf{z}_k = \mathbf{X}_i[b_k : e_k],
\]
so enrollment lives in the same representation space the decoder already consumes. The enrollment set $\mathcal{E} = \{\mathcal{E}_k \mid k \in
\mathcal{S}\}$ stores only label--vector pairs; so memory scales with the number of speakers rather than with recording length.

\paragraph{Candidate filtering and selection.} Let $\mathcal{U}_k$ be the
  set of utterances the model has attributed to speaker $k$ so far, each
  with its predicted start and end time. At shorter chunk sizes a
  speaker's turn is often split across chunk boundaries, so few
  individual segments reach the enrollment duration. Before filtering,
  we therefore merge consecutive same-speaker segments separated by a
  gap below $1$\,s into a single candidate.
  %; for such a merged candidate, the encoder representation is taken as the concatenation of the corresponding slices from each contributing chunk. %
  Candidates are then
  the (possibly merged) members of $\mathcal{U}_k$ whose duration
  exceeds a minimum $M_{\min}$,
  \[
    \mathcal{U}_k^{\prime} = \{\mathbf{U}_i^{j} \in \mathcal{U}_k \mid
      e_i^{j} - b_i^{j} \ge M_{\min}\}.
  \]
  Candidates are further filtered by temporal overlap: one is discarded
  if more than a fraction $\rho = 0.2$ of its predicted span intersects
  a span attributed to a different label, using the model's own emitted
  timestamps as the overlap signal. If fewer than two candidates
  survive, the filter is relaxed to avoid an empty enrollment. Among
  the survivors we take the medoid under cosine distance between
  encoder representations,
  \[
    \mathbf{U}_k^{\star} = \arg\min_{u \in \mathcal{U}_k^{\prime}}
      \frac{1}{|\mathcal{U}_k^{\prime}| - 1} \sum_{v \neq u}
      d_{\cos}\!\left(\mathbf{z}_u, \mathbf{z}_v\right),
  \]
  where $\mathbf{z}_u$ is the mean-pooled encoder representation of
  utterance $u$, and trim it symmetrically about its center to at most
  $M_{\max}$. The duration bounds $M_{\min} = 3$\,s and
  $M_{\max} = 8$\,s are not independently tuned: during training, the enrollment audio for each speaker
  is sampled uniformly in $[3, 8]$\,s, and the inference-time bounds
  match that training distribution.
  
  \paragraph{Enrollment update.} Early enrollments are drawn from few
  candidates, so at every slide the medoid of each already-enrolled
  speaker's current candidate pool is recomputed and replaces the
  existing reference only if it passes two gates: (i) its representation
  has cosine similarity of at least $\tau$ to the current reference;
  and (ii) its mean distance to the speaker's other candidates is lower
  than that of the current reference, i.e.\ it comes from a tighter
  cluster. The threshold $\tau = 0.6$ is set to the empirical mean of
  within-speaker cosine similarity between enrollment-length utterances
  drawn from the same conversation on our training data, so an updated
  reference is accepted only if it is at least as consistent with the
  current one as a typical same-speaker pair.

\section{Speaker-attributed ASR Evaluation Metrics}
\label{app:metrics}

This appendix details the metrics commonly reported for SA-ASR, which score what was said and who said
it with different weightings.
% We report cpWER throughout, and WDER where prior work does.

\paragraph{cpWER.} Concatenated minimum-permutation WER is our primary metric. Within a scoring unit,
all hypothesis utterances sharing a speaker label are concatenated in time order, the same is done for
the reference, and WER is computed under the permutation of speaker labels that minimizes total errors.
cpWER therefore charges both recognition and attribution errors in one number, and is invariant to which
index the system happens to assign a speaker.

\paragraph{WDER.} Word diarization error rate~\cite{shafey2019joint} scores attribution at the word
level. The hypothesis words are aligned to the reference words, and when absolute identities are unknown,
reference speakers are mapped to hypothesis speakers by the error-minimizing one-to-one assignment
(Hungarian algorithm~\cite{kuhn1955hungarian}). Then
$\mathrm{WDER} = (S_{\mathrm{IS}} + C_{\mathrm{IS}})/(S + C)$, where $S$ and $C$ are the numbers of
substituted and correctly recognized words, and $S_{\mathrm{IS}}$ and $C_{\mathrm{IS}}$ the numbers of those
carrying an incorrect speaker label. Insertions and deletions are excluded, because their speaker labels
cannot be mapped to the reference unambiguously, so WDER is reported alongside a WER-type metric. Because
only aligned words enter the ratio, WDER isolates attribution from recognition more directly than
cpWER, which charges both in a single number. It is also independent of how precisely the system places
segment boundaries in time, depending only on which speaker each word is assigned to.

\paragraph{SA-WER.} Speaker-attributed WER~\cite{kanda2020joint} compares each reference speaker's
transcript with the hypothesis words assigned to that same \emph{named} speaker, with no permutation search.
It therefore applies only to absolute attribution, where speaker identities are supplied a priori; for such
systems cpWER is a lower bound on SA-WER.

\paragraph{Further reading.} For detailed metric definitions, their efficient computation, and the pitfalls of comparing across
them, we refer the reader to \citet{vonneumann2023definitions},
\citet{vonneumann2025longform}, and the \texttt{MeetEval}
toolkit~\cite{vonneumann2023meeteval}, whose implementation we use for cpWER.

\section{Flavors of AMI Evaluation and Their Effect on cpWER}
\label{app:ami_flavours}
\label{app:protocol}
\label{app:numspk}

AMI is reported under several incompatible protocols, and the choice changes cpWER by more than most
modeling contributions do. This appendix makes the dependence explicit.

\paragraph{Short-form protocols.}
Most existing work reports AMI metrics under the short-form protocol to match the training setup: AMI recordings run 10--50 minutes, far beyond
what most speaker-attributed ASR systems are trained on. A long recording is therefore partitioned into
segments, each decoded independently, with metrics micro-averaged across segments, and this is by a wide
margin the most commonly reported setting. Two families of partition are used in the literature. \emph{Utterance-group} segmentation~\cite{kanda2021large} groups temporally
overlapping utterances so that conversational context and overlap are preserved inside a segment; it
is the most widely adopted protocol and is our default. \emph{Uniform} segmentation cuts fixed-length
windows regardless of utterance boundaries, which is simpler but can create speaker mixtures that do
not correspond to conversational turns. Short-form evaluation therefore measures local transcription
and attribution accuracy under bounded context.

\paragraph{Long-form protocol.}
Long-form evaluation treats each recording as a single instance: the system must emit a complete
speaker-attributed transcript and cpWER is computed at the recording level. Even when inference runs
internally over shorter windows, the output must keep speaker identities consistent across the whole
recording, which requires resolving speaker permutations across windows rather than only within them.
This is substantially harder and less commonly reported; prior work generally relies on post-hoc
clustering or offline speaker reconciliation (Section~\ref{sec:related_word}). Some recent work instead
scores recordings capped at a fixed length (e.g.\ 480\,s, \citealp{tu2026vibevoicestreaming}); this keeps
more context than short-form segmentation but avoids tracking speaker identity across a full meeting.

\paragraph{Why segmentation moves cpWER.} cpWER is computed within a scoring unit, so the partition of a
recording into units determines how many speakers must be disambiguated at once. Table~\ref{tab:numspk_dist}
shows the mechanism: cpWER rises steeply and monotonically with the number of speakers in a segment,
more than doubling between one-speaker and four-speaker segments for every system measured.
Table~\ref{tab:seg_sdist} quantifies this for \emph{SPARC-30s}, varying only the
audio segmentation. As the fixed window grows from 30\,s to 120\,s, the share of reference words landing in four-speaker segments rises from 0.22 to 0.74 while single-speaker words fall from 0.16 to 0.02, and the aggregate cpWER rises monotonically with it.
The practical consequence is that a cpWER figure is meaningless without its protocol, and that
comparisons against published numbers obtained under a different partition are approximate at best. We
therefore report the segmentation for every number we quote, and where we compare against prior work we
do so within a segmentation family rather than across families (Appendix~\ref{app:speechllm}).

\begin{table}[t]
\centering
\small
\setlength{\tabcolsep}{4pt}
\begin{tabular}{l c c c}
\toprule
\textbf{Seg} & \textbf{Dist} & \textbf{IHM-Mix} & \textbf{SDM} \\
\midrule
Utt-group & 0.38 / 0.27 / 0.23 / 0.13 & \textbf{12.3} & \textbf{17.9} \\
30s       & 0.16 / 0.27 / 0.35 / 0.22 & 16.1 & 22.8 \\
60s       & 0.09 / 0.16 / 0.37 / 0.38 & 16.7 & 23.4 \\
90s       & 0.05 / 0.09 / 0.29 / 0.58 & 17.4 & 23.9 \\
120s      & 0.02 / 0.03 / 0.21 / 0.74 & 18.2 & 26.0 \\
\bottomrule
\end{tabular}
% \vspace{-1mm}
\caption{Segmentation comparison, \emph{SPARC-30s}, cpWER (\%). \textbf{Dist} is the share of
reference words in segments with 1 / 2 / 3 / 4 speakers.}
\label{tab:seg_sdist}
\end{table}

\begin{table}[t]
\centering
\small
\setlength{\tabcolsep}{4.5pt}
\begin{tabular}{c c ccc}
\toprule
 & \textbf{IHM-Mix} & \multicolumn{3}{c}{\textbf{SDM}} \\
\cmidrule(lr){2-2} \cmidrule(lr){3-5}
\textbf{\#Spk} & \textbf{SPARC} & \textbf{SPARC} & \textbf{Conf-AED} & \textbf{MT-Whisp.} \\
\midrule
1 & 6.5  & 10.7 & 14.7 & 12.0 \\
2 & 11.5 & 17.7 & 19.6 & 20.2 \\
3 & 17.1 & 23.1 & 25.7 & 29.3 \\
4 & 23.2 & 30.5 & 35.5 & 40.6 \\
\bottomrule
\end{tabular}
% \vspace{-1mm}
\caption{cpWER (\%) by speakers per segment, utterance groups.
Conf-AED~\cite{kanda2021large} and MT-Whisp.\ (Whisper-large)~\cite{li2023adapting} are AMI SDM.}
\label{tab:numspk_dist}
\end{table}

\section{Latency Measurement}
\label{app:latency_meas}

Latency is analytical rather than wall-clock. For a word $w$ with acoustic end $t^{\mathrm{end}}_w$ we
locate the inference chunk that completes it and charge the remaining wait
$\Delta^{\mathrm{chunk}}_w = t^{\mathrm{ready}}_w - t^{\mathrm{end}}_w$, where $t^{\mathrm{ready}}_w$
is the time that chunk closes. We then add the constant encoder latency $T_{\mathrm{enc}}=30$\,ms and the language-model cost, approximating prefill by
$\mathrm{TTFT}-\mathrm{TPOT}$ and each subsequent token by $\mathrm{TPOT}$, both taken from published
measurements of a served Qwen3-4B endpoint (vLLM~0.24, one NVIDIA RTX 5090)~\cite{pegainfer2026qwen3_4b}
under the load reported in Table~\ref{tab:latency}. Crucially $N_w$ is \emph{cumulative}
within the chunk: it counts every token emitted before $w$, including speaker labels and earlier
words, because the decoder must pass through them before $w$ appears. Token counts are taken from the
model's own output for that chunk using the model tokenizer, and word times from the reference
annotation.
We assume a real-time factor below one, which we verified holds with a wide margin, so each chunk is processed before the next arrives, no backlog accumulates, and no queueing term is needed.

\section{DPO Details}
\label{app:dpo}
This appendix details the DPO stage of Section~\ref{sec:training}.

\paragraph{Pair construction.} Each training window, a segment of a training recording that fits with its
prompt within the 8K-token context, yields one preference pair and is one training instance.
The SFT model decodes the window chunk by chunk, conditioning each chunk on its own previously generated
chunks; its serialized per-chunk output (speaker labels, words and utterance timestamps) is the
\emph{rejected} response, and the ground-truth serialization of the same chunks is the \emph{chosen}
response. The past chunks in the context therefore differ between the two sides: they are ground truth
in the chosen response and the model's own output in the rejected one, so the preference contrasts the
reference trajectory with the model's actual trajectory, including errors propagated from earlier
chunks. Both responses share the same prompt, i.e.\ system instruction, enrollment block and speech
chunks: the enrollment order and speaker-label map used at decoding time are recorded and reused when
the pair is built, so the two sequences differ only in the assistant text. Windows in which the two
responses coincide on every chunk are discarded.

\paragraph{Objective.} With $x$ the shared prompt and speech chunks, $y_w$ and $y_l$ the chosen and rejected
assistant sequences, $\pi_\theta$ the policy and $\pi_{\mathrm{ref}}$ the frozen SFT model, which also
initializes $\pi_\theta$, we minimize the DPO loss~\cite{rafailov2023direct}
\begin{equation*}
-\log\sigma\Bigl(\beta\log\tfrac{\pi_\theta(y_w\mid x)}{\pi_{\mathrm{ref}}(y_w\mid x)}
-\beta\log\tfrac{\pi_\theta(y_l\mid x)}{\pi_{\mathrm{ref}}(y_l\mid x)}\Bigr),
\end{equation*}
where each log-probability is summed over all assistant tokens of all chunks of the window, speaker labels
and timestamps included.

\section{LibriSpeechMix: Absolute-Attribution Systems}
\label{app:lsmix_abs}

\begin{table}[t]
\centering
\small
\setlength{\tabcolsep}{3pt}
\begin{tabular}{@{}l c c cc@{}}
\toprule
\textbf{System} & \textbf{Str.} & \textbf{Attr.} & \textbf{cpWER} & \textbf{SA-WER} \\
\midrule
SOT LSTM SA-ASR & \xmark & abs. & 8.7 & 9.9 \\
SOT Conformer SA-ASR & \xmark & abs. & 4.3 & 6.4 \\
\midrule
t-SOT TT-18 $t$-vec, $+2$w & \cmark & abs. & 7.9 & 8.5 \\
t-SOT TT-18 $t$-vec, $+8$w & \cmark & abs. & 7.0 & 7.8 \\
t-SOT TT-36 $t$-vec, $+8$w & \cmark & abs. & 6.5 & 7.4 \\
t-SOT TT-36 $t$-vec, 2.56\,s & \cmark & abs. & 4.7 & 5.8 \\
\bottomrule
\end{tabular}
% \vspace{-1mm}
\caption{LibriSpeechMix 2-speaker-mixed, absolute attribution.
``Str.'': streaming. SOT LSTM/Conformer SA-ASR from~\citet{kanda2021end};
t-SOT $t$-vector from~\citet{kanda2022streaming2}.}
\label{tab:lsmix_abs}
\end{table}

Some of the strongest published LibriSpeechMix results are obtained under \emph{absolute} attribution, and are
therefore separated from Table~\ref{tab:short_form}. These systems are evaluated on \emph{ASR+SID}: a
speaker inventory is supplied and each word must be assigned to a \emph{named} speaker.
\citet{kanda2022streaming2} give 8 speaker profiles per test mixture, each built from 2 enrollment
utterances. This is easier than our setting in one respect, since identity is given rather than discovered,
and harder in another, since a permutation of the labels is no longer acceptable. The appropriate metric is
SA-WER, which requires the named speaker to be correct; cpWER is permutation-invariant and therefore acts
as a \emph{lower bound} on SA-WER for such systems. The gap between cpWER and SA-WER is
consistently 0.6--2.1 points, so a cpWER comparison understates what an absolute-attribution system must
achieve.

\section{AMI Baselines}
\label{app:ami_baselines}
\label{app:speechllm}

\begin{table}[t]
\centering
\small
\setlength{\tabcolsep}{4pt}
\begin{tabular}{@{}l cc@{}}
\toprule
\textbf{Model} & \textbf{IHM-Mix} & \textbf{SDM} \\
\midrule
\multicolumn{3}{@{}l}{\emph{Utterance groups}} \\
TagSpeech & NA & 42.6 \\
GLSC-SDR & NA & 23.3 \\
Gemini-2.0-flash$^\dagger$ & NA & 33.8 \\
Qwen2.5-Omni-7B$^\dagger$ & NA & 49.9 \\
Qwen3-Omni-30B$^\dagger$ & NA & 38.8 \\
Pyannote+Whisper$^\dagger$ & NA & 43.6 \\
\midrule
\multicolumn{3}{@{}l}{\emph{Fixed 15--25\,s windows}} \\
DM-ASR & 21.3 & NA \\
\multicolumn{3}{@{}l}{\emph{Fixed 240\,s windows}} \\
Gemini-2.5-Pro$^\ddagger$ & 29.6 & 34.8 \\
Gemini-3-Pro$^\ddagger$ & 22.3 & 26.9 \\
\midrule
\multicolumn{3}{@{}l}{\emph{Streaming, recordings capped at 480\,s}} \\
Azure CT$^\S$ & 31.9 & 41.4 \\
Google STT$^\S$ & 40.2 & 46.7 \\
\bottomrule
\end{tabular}
% \vspace{-1mm}
\caption{Concurrent speech-LLM and commercial systems for multi-speaker ASR on AMI, cpWER (\%). $^\dagger$ As reported by TagSpeech; $^\ddagger$ as reported by VibeVoice-ASR,
which chunks the input at 240\,s for the Gemini models; $^\S$ as reported by
VibeVoice-ASR-Streaming~\cite{tu2026vibevoicestreaming} (Azure Conversation Transcription; Google Cloud STT
with its final revised speaker labels).
Systems: TagSpeech~\cite{huo2026tagspeech}; GLSC-SDR~\cite{dai2026glsc}; DM-ASR~\cite{li2026dmasr}, which uses an
S2SND~\cite{cheng2024s2snd} front end.
Baselines: Gemini-2.0-flash~\cite{google2024gemini2flash};
Gemini-2.5-Pro~\cite{comanici2025gemini25}; Gemini-3-Pro~\cite{google2025gemini3};
Qwen2.5-Omni~\cite{xu2025qwen25omni}; Qwen3-Omni~\cite{xu2025qwen3omni};
pyannote.audio~\cite{bredin2023pyannote} paired with Whisper~\cite{radford2023whisper}.}
\label{tab:concurrent}
\end{table}

This appendix collects AMI systems beyond what's listed in Table~\ref{tab:short_form}. All report cpWER above the
systems we compare against there, so they are given for completeness rather than as competitive reference points.

\subsection{Speech-LLM Based Systems}

A second wave of speech-LLM systems for multi-speaker ASR appeared concurrently with this work.
Table~\ref{tab:concurrent} places them alongside SPARC on the two axes that matter for a fair
reading of AMI cpWER: whether inference is streaming, and how the test audio is partitioned.
Every system discussed here consumes each test
segment in full before emitting text, and several additionally require a pass over the entire
recording. VibeVoice-ASR is explicit that it ``processes the entire audio recording in a single
pass'' and ``abandons the sliding-window paradigm'', supporting up to 60 minutes of context;
TagSpeech lists real-time deployment as a limitation and reports that long recordings
(30--50 minutes) are handled by chunk-wise inference in a separate best-of-both-worlds stage;
GLSC-SDR performs offline HDBSCAN clustering of speaker embeddings over the whole corpus to build
its hierarchical labels; DM-ASR conditions the LLM on the output of a front-end diarizer
(DiariZen or S2SND) run over the full recording, so its speaker priors are unavailable causally.
None of the four reports a latency measurement.

%\paragraph{Segmentation is not comparable across the group.}
Three of the four evaluate on utterance groups, the protocol of \citet{kanda2021large} that we also adopt:
TagSpeech states that ``adjacent utterances with no duration gaps are treated as one data sample'',
and GLSC-SDR describes the same construction as ``turn-group-based audio segmentation''. DM-ASR
instead cuts long-form recordings into fixed 15--25\,s clips, and VibeVoice-ASR decodes the whole
meeting at once. As Table~\ref{tab:seg_sdist} shows, this choice alone moves AMI cpWER by roughly
six absolute points for an unchanged model and reference, because it changes how many concurrent
speakers a segment contains. Numbers in Table~\ref{tab:concurrent} should therefore be compared
only within a segmentation row, not across the table.

\subsection{Proprietary Multimodal Systems}

Several of these papers evaluate Gemini as an
end-to-end SA-ASR system, and the picture is mixed. VibeVoice-ASR feeds Gemini 240\,s chunks --
chosen because the Gemini models ``exhibit substantial timestamp inaccuracies and occasional
content hallucinations'' on long-form input -- and reports AMI IHM-Mix cpWER of 29.6 for
Gemini-2.5-Pro and 22.3 for Gemini-3-Pro, against 20.4 for VibeVoice-ASR itself. On the
time-constrained variant the gap widens sharply (tcpWER 38.4 and 63.7 versus 20.8), indicating
that Gemini-3-Pro's otherwise competitive cpWER comes with badly misplaced speaker boundaries. TagSpeech reaches the same conclusion from a different direction, selecting
Gemini-2.0-flash over Gemini-2.5/3.0-Pro specifically because the larger models fall into
``recursive hallucination loops'', and reporting a non-trivial rate of unparseable outputs for
every proprietary baseline. General-purpose multimodal models are thus not yet a settled reference
point for speaker-attributed transcription.

\end{document}